\documentclass[aps,prd,twocolumn,amsmath,amssymb,superscriptaddress,preprintnumbers]{revtex4-2}

\newcommand{\dd}{\mathrm{d}}
\newcommand{\ii}{\mathrm{i}}
\newcommand{\measB}[1]{\left[\dd^{D}#1\right]}

\newcommand{\LamB}{\overline{\Lambda}}
\newcommand{\LamBsq}{\overline{\Lambda}^2}

\usepackage{graphicx}
\usepackage{hyperref}
\usepackage{cleveref}
\usepackage[nolist,nohyperlinks]{acronym}
\usepackage{soul}
\usepackage{xcolor}
\usepackage{comment}
\usepackage{tikz}
\newacro{UV}[UV]{ultraviolet}
\newacro{IR}[IR]{infrared}
\newacro{NNLO}[N$^2$LO]{next-to-next-to-leading order}
\newacro{NNNLO}[N$^3$LO]{next-to-next-to-next-to-leading order}
\newacro{IBP}[IBP]{integration-by-parts}
\newacro{DE}[DE]{differential equation}
\newacro{MI}[MI]{master integral}
\newacro{QCD}[QCD]{Quantum Chromodynamics}
\newacro{QED}[QED]{Quantum Electrodynamics}
\newacro{LTD}[LTD]{loop-tree duality}
\newacro{TLTD}[tLTD]{thermal loop-tree duality}

\usetikzlibrary{decorations.pathmorphing,decorations.markings,arrows.meta}
\tikzset{
  quark/.style={thick,postaction={decorate,decoration={markings,
     mark=at position .5 with {\arrow[xshift=1.6pt]{Stealth[length=3.2pt,width=3pt]}}}}},
  gluon/.style={decorate,decoration={coil,aspect=0.6,amplitude=1.25pt,segment length=2.9pt},semithick},
  ttl/.style={font=\scriptsize}
}

\begin{document}

\title{Pressure of cold quark matter at four loops}

\preprint{CERN-TH-2026-361}

\author{Samuel Abreu}
\email{samuel.abreu@ugr.es}
\affiliation{Departamento de Fisica Teorica y del Cosmos, Universidad de Granada, Campus de Fuentenueva, E-18071 Granada, Spain}

\author{Maximilian Delto}
\email{maximilian.delto@cern.ch}
\affiliation{Theoretical Physics Department, CERN, CH-1211 Geneva 23, Switzerland}

\author{Aleksi Kurkela}
\email{aleksi.kurkela@uis.no}
\affiliation{Faculty of Science and Technology, University of Stavanger, NO-4036 Stavanger, Norway}

\date{\today}

\begin{abstract}
We present the pressure of cold quark matter through \ac{NNNLO}\acused{NNLO} in the weak-coupling expansion in \ac{QCD}, the first increase of the perturbative order of this quantity since Freedman and McLerran's classic 1977 \ac{NNLO} result. Our evaluation of the required finite-density four-loop Feynman diagrams relies on novel cutting rules that map them onto phase-space integrals over on-shell amplitudes in vacuum. In this representation, we use integration-by-parts relations to reduce the problem to a manageable set of master integrals, which we evaluate with the method of differential equations. The flexibility of the new method also allows us to obtain, with minimal effort, the pressure for flavor-dependent chemical potentials, the pressure difference between \ac{QCD} and its phase-quenched version, and the pressure in cold \ac{QED}.
\end{abstract}

\maketitle

\section{Introduction}
\label{sec:introduction}

In the past two decades, advances in multi-loop calculations
have sharpened theoretical predictions for observables ranging
from collider cross sections to gravitational waves from compact binaries. 
Two major developments underlie much of this progress.
\Ac{IBP} identities~\cite{Tkachov:1981wb,Chetyrkin:1981qh,
Laporta:2000dsw} are used to
reduce a large number of Feynman integrals entering
a calculation to a smaller basis of \acp{MI}, 
which can be efficiently evaluated with the method 
of \acp{DE}~\cite{Kotikov:1990kg,Remiddi:1997ny,Gehrmann:1999as}.
Progress in multi-loop calculations in thermal field theory has
been considerably slower, and many phenomenologically important
quantities are known only to low loop orders. A fundamental
complication is that the analytic structure of propagators
depends on the occupation of states in the medium. Even at
zero temperature, the pole prescriptions of quark propagators
change across the Fermi surface, introducing phase-space
constraints that complicate the application of standard
multi-loop techniques.

Among the best studied of these quantities is the pressure of cold QCD
at finite quark chemical potential, which plays an important role in
constraining the neutron-star equation of state~\cite{Komoltsev:2021jzg}
and was computed through \ac{NNLO} nearly half a century
ago~\cite{Freedman:1976ub}. At \ac{NNNLO}, the pressure receives
soft, mixed, and hard contributions \cite{Gorda:2021znl, Gorda:2021kme},
\begin{align}
    p = p_\text{free}
    + \alpha_s p_1^h &+ \alpha_s^2 p_2^h + \alpha_s^3 p_3^h \nonumber\\
    &+ \alpha_s^2 p_2^s + \alpha_s^3 p_3^s \nonumber\\
    &\hphantom{{}+ \alpha_s^2 p_2^s} + \alpha_s^3 p_3^m ,
    \label{eq:schematics}
\end{align}
where $p_\text{free}$ denotes the pressure of a free quark gas.
The soft and mixed contributions involve gluons whose propagation
is strongly modified by the dense medium. These medium effects
become important at momenta of order the Debye screening mass
$m_E\sim g\mu$, which is parametrically smaller than the hard
scale set by the quark chemical potential $\mu$. 
Both contributions have been computed using hard-thermal-loop
effective theory to resum these effects~\cite{Kurkela:2016was,
Gorda:2018gpy,Gorda:2021kme,Gorda:2021znl,Gorda:2023mkk}. 
The so-far unknown hard contribution $p_3^h$ is given by the 
sum of all connected four-loop vacuum Feynman diagrams with 
at least one closed quark loop.

At \ac{NNLO}, mass corrections to the \ac{QCD} pressure were
computed using a three-step procedure~\cite{Kurkela:2009gj}.
First, the fermionic frequency integrals were evaluated. This
amounted to a set of cutting rules (see also
Ref.~\cite{Ghisoiu:2016swa}), whereby a vacuum diagram at
finite chemical potential is written as a sum of cut diagrams,
each corresponding to a vacuum scattering amplitude with
on-shell external legs. Loop corrections to these amplitudes
were then computed as functions of the external kinematics
using \ac{IBP} reduction techniques and \acp{MI} known
in the literature. Finally, the resulting amplitudes were
integrated over the momenta of the external legs, with all
dependence on the chemical potential contained in the allowed
phase space.

More recently, \ac{LTD}~\cite{Catani:2008xa,Bierenbaum:2010cy,
Capatti:2019ypt,Runkel:2019yrs,Capatti:2020ytd,
JesusAguilera-Verdugo:2020fsn,
Aguilera-Verdugo:2020set,Capatti:2022mly}
has been adapted to thermal field theory. The \ac{TLTD} framework 
has been used extensively at \ac{NNNLO}: first to compute the 
pressure difference between \ac{QCD} and its phase-quenched 
version~\cite{Navarrete:2024zgz}, then to make substantial 
progress on the full \ac{QCD} pressure~\cite{Karkkainen:2025nkz}, 
and finally to obtain the cold pressure in 
\ac{QED}~\cite{Karkkainen:2026yak}. 

In this Letter, we present a novel method to compute vacuum 
graphs in dense settings, and apply it to the four-loop 
calculation of $p_3^h$ in \ac{QCD}. We develop an improved 
version of cutting rules that yields vacuum Feynman integrals 
with explicit Feynman pole prescriptions, and combine
it with a method to apply \ac{IBP} identities to loop and 
phase-space integrals \textit{simultaneously}. With this setup,
we reduce the problem to the evaluation of a small set of 
\acp{MI}, which we evaluate to high precision using \acp{DE} in 
an auxiliary mass~\cite{Liu:2017jxz}. 
The methods developed here by themselves constitute a result:
they are suitable for extending the 
calculation to higher loop orders and to other 
zero-temperature quantities relevant to neutron-star physics. 

In what follows, we first briefly describe the calculation; a 
more detailed discussion will be given elsewhere~\cite{newapp}.
We then present results for the pressure in \ac{QCD}, including
the difference between \ac{QCD} and its phase-quenched version,
and for the pressure in cold \ac{QED}.
We close with our conclusions.

\section{Overview of the calculation}
\label{sec:calc}

\emph{Cutting rules.}
At zero temperature and any loop order, the hard contribution to the pressure in 
the grand-canonical ensemble is a linear combination of Euclidean scalar integrals of the form~\footnote{We normalize integrals as \[\measB{P_{1\dots L}} = \prod\nolimits_{l=1}^L \left( \frac{e^{\gamma_E} \LamBsq}{4\pi} \right)^{\epsilon} \frac{\dd^D P_l}{(2\pi)^D}\,,\] where $\LamB$ is the $\overline{\mathrm{MS}}$ renormalization scale.}
\begin{equation}
  \mathcal F_{\vec\nu}(\{ \mu_j\})
  = \int \measB{P_{1\dots L}}
    \prod_{j\in J} D_{\mathrm E,j}^{-\nu_j} \,,
  \label{eqn:def-eculidean-F-topos}
\end{equation}
where we employ $D=4-2\epsilon$ dimensional
regularization to regulate both \ac{UV} and \ac{IR} divergences.
The index set $J$ labels the propagators and 
$\vec\nu=(\nu_j)_{j\in J}$ specifies their integer powers.
Chemical potentials enter quark propagators as an imaginary
shift in the Euclidean frequency. Orienting momenta along the quark-number flow, we write
\begin{equation}
  D_{\mathrm E,j}=(Q_j^0+\ii\mu_j)^2+E_j^2,
  \qquad E_j^2=\mathbf Q_j^2+m_j^2 \,,
\end{equation}
with line momenta $Q_j=\sum_{l=1}^L\lambda_l^{(j)}P_l$,
routing coefficients $\lambda_l^{(j)}\in\{0,\pm1\}$, and chemical potentials  
$\mu_j$ that are nonzero for quark lines and vanish for gluons and ghosts.  

To bring these integrals into a form amenable to standard
multi-loop techniques, we develop a set of cutting rules.
Our starting point
is a simultaneous clockwise rotation of all $L$ loop-energy
contours toward the imaginary axis.
We parametrize the contours
by $P_l^0=(\ii-\sigma)t_l$, with $t_l$ running from $+\infty$
to $-\infty$ and $l=1 \dots L$. The Euclidean and Minkowski contours correspond
to the limits $\sigma\to\infty$ and $\sigma\to0^+$, respectively.
Collecting $k_l=(t_l,\mathbf{P}_l)$, the Minkowski line momenta are
\begin{equation}
  q_j=\sum_{l=1}^L\lambda_l^{(j)}k_l+\mu_j n \,, 
\end{equation}
where $n=(1,\mathbf{0})$ specifies the rest frame of the medium, and we obtain
\begin{equation}
  -D_{\mathrm E,j}
  = \bigl[q_j^0+\ii\sigma(q_j^0-\mu_j)\bigr]^2-E_j^2 .
  \label{eq:rotated-denominator}
\end{equation}

For gluons and ghosts, $\mu_j=0$ and the limit $\sigma\to0^+$ gives the
vacuum Feynman prescription. For a quark, the negative-energy
pole retains its vacuum prescription, while the positive-energy
pole approaches the real axis from below for $E_j>\mu_j$ and
from above for $E_j<\mu_j$. The change in prescription gives rise
to a residue at the positive-energy pole, allowing us to
decompose the medium quark propagator into a free propagator
and a cut term,
\begin{align}
  \lim_{\sigma\to0^+}\frac{1}{-D_{\mathrm E,j}} 
  ={} & \frac{1}{D_{j}^0}  + \frac{2\pi\ii}{2E_j}\,
     \theta(\mu_j-E_j)\,\delta(q_j^0-E_j)\,,
  \label{eq:finite-density-cut}
\end{align}
where $D_{j}^0  = q_j^2-m_j^2+\ii 0^+ $.

Expanding the product of propagators in
Eq.~\eqref{eqn:def-eculidean-F-topos} thus expresses the
finite-density contribution as phase-space integrals over
vacuum scattering amplitudes with external on-shell quarks. Focusing on thermodynamically relevant $\mu$-dependent integrals $\Delta \mathcal{F}$ by removing uncut contributions, we finally arrive at~\footnote{This decomposition is known in nuclear many-body
theory as the medium-insertion formalism,
see e.g.~Refs.~\cite{Serot:1997xg,Lutz:1998uz,Kaiser:2001jx}.
For a derivation from the generating functional,
see Ref.~\cite{Oller:2001sn}.}
\begin{align}
    \label{eqn:F-cut-expanded}
    &\Delta \mathcal{F}_{\vec{\nu}}(\{ \mu_j\}) =
    {} (-1)^{\nu+L} \sum_{\emptyset \neq C \subseteq F}  \ii^{|C|+L}  \int  \measB{k_{1\dots L}}  \,  \\
    & \times \left[ \prod_{j \in J \setminus C } \left[ D_{j}^0 \right]^{-\nu_j} \right] 
    \left[ \prod_{j \in C} \theta(\mu_j -n\!\cdot\!q_j) 
    (2\pi \ii)\delta^+(q_j^2-m_j^2)  \right] \nonumber\,,
\end{align}
where $\nu=\sum\nu_j$, $\delta^+(q_j^2-m_j^2)=\delta(q_j^0-E_j)/(2E_j)$, and $F \subseteq J$ denotes the index set of quark propagators, of which we cut the ones in the non-empty subset $C$.

In Eq.~(\ref{eqn:F-cut-expanded}), all dependence on the
chemical potential is contained in 
$\theta$-functions that provide an upper bound on energies of cut quark lines, restricting their three-momenta within the Fermi sphere. Compared to those in Refs.~\cite{Kurkela:2009gj,Ghisoiu:2016swa}, our representation closely resembles common multi-loop Feynman integrals in vacuum, albeit with two surmountable differences. First, integrals over on-shell quark momenta, imposed by $\delta^+(q_j^2-m_j^2)$, for which we employ reverse unitarity~\cite{Anastasiou:2002yz}. Second, non-trivial constraints on their energy, imposed by $\theta(\mu_j -n\!\cdot\!q_j)$, which generate inhomogenous boundary contributions when derivatives in the \ac{IBP} relations act on them, i.e.
\begin{align}
    \label{eqn:IBP-boundary-generic}
    & (\partial_k\!\cdot\!v) \, \theta[f(k)] \, g(k) \nonumber \\
    ={} &  \theta[f(k)]   (\partial_k\!\cdot\!v)  g(k) + g(k) \delta[f(k)]  (\partial_k\!\cdot\!v) \, f(k)  \,,
\end{align}
with $k$ being one of the integration momenta and $v$ arbitrary. However, as was realized in Ref.~\cite{Baranowski:2021gxe}, additional $\delta$-functions in boundary contributions are also amenable to reverse unitarity and themselves fulfill \ac{IBP} relations, making it straightforward to recursively build an integral reduction framework.

\emph{Technical setup.} 
We generate the Euclidean Feynman diagrams contributing to the pressure in
Feynman gauge using \texttt{FeynGraph}~\cite{FeynGraph}, perform colour and Lorentz algebra with \texttt{FORM}~\cite{Vermaseren:2000nd,Kuipers:2012rf,Kuipers:2013pba,Ruijl:2017dtg}, apply the cutting rules discussed above, and identify symmetries among scalarized integrals using
\texttt{feynson}~\cite{Maheria:2022dsq}. IBP 
identities, including the inhomogeneous contributions discussed above, are generated with a purpose-built code
that optimizes the seeding of the relations. 
Resulting linear systems are interfaced with \texttt{ratracer}~\cite{Magerya:2022hvj}, which itself
builds upon \texttt{FireFly}~\cite{Klappert:2019emp,Klappert:2020aqs} to
solve them over finite fields and reconstruct the
rational functions.  We employ this setup to
reduce the pressure to an independent set of a few hundred
\acp{MI}.

In order to evaluate the integrals, we follow the ideas in Refs.~\cite{Liu:2017jxz,Liu:2022chg,Huang:2026rjb}, 
and insert an auxiliary mass $\eta$ into the uncut propagators.
At $\eta=\infty$, the integrals factorize into simpler integrals that
can be easily evaluated. We then build a \ac{DE} to evolve the solution from 
$\eta=\infty$ to $\eta=0$. The construction of the \ac{DE} is done with
the same IBP reduction setup discussed above, and the transport to $\eta=0$ is
done at fixed numerical values of $\epsilon$ using the
\texttt{C++} solver of Ref.~\cite{Huang:2026rjb}.
From these evaluations, we reconstruct the Laurent expansion around
$\epsilon=0$ of either the individual \acp{MI} or
directly of the various pressures discussed in the next section. 
We repeat the calculation on two
shifted $\epsilon$ grids to assess the numerical precision
of our results. 

The purpose-built IBP generator and the interface
between the various codes were developed with the assistance of
\texttt{Claude}. The computation required about 1.5k CPU hours, including all checks,
with the dominant part being the flows from $\eta=\infty$ to $\eta=0$.  

We perform several nontrivial checks of our calculation.
While individual \ac{IBP}-reduction coefficients and \acp{MI} 
contain higher-order poles in $\epsilon$, we observe the predicted cancellation
up to single and double \ac{IR}
poles in the \ac{UV} renormalized hard pressure.
Those are found to cancel
when adding the
soft and mixed contributions \footnote{
See however the discussion below Eq.~\eqref{eq:IRSinglePoles}.
}.
This constitutes a non-trivial check of our calculation. 
A further nontrivial check is provided by the reality of
the pressure. Individual cut integrals can be complex or
even purely imaginary. We retain all imaginary parts
throughout the calculation, including those of purely
imaginary dependent cuts, and use the precision of their
cancellation as an independent estimate of our numerical
accuracy.
Finally, we perform an independent evaluation of the
four-loop ring diagram, consisting of three quark bubbles
connected by three gluon propagators. This diagram accounts
for the entire $N_f^3$ contribution to the four-loop
pressure and can be evaluated to high precision as a
low-dimensional integral. We find agreement with our
cutting-rule calculation to more than 30 digits.

\section{Results}

\begin{table*}[t]
  \centering
  \renewcommand{\arraystretch}{1.4}
  \begin{tabular}{cccc}
    \hline\hline
    Color factor & $p_{0,2}^h$ & $p_{0,1}^h$ & $p_{0,0}^h$ \\
    \hline
    $N_f C_A^2$
    & $-\frac{121}{36}$
    & $-\frac{1715}{108}$
    & $-18.262159116331128578$ \\
    $N_f C_A C_F$
    & $0$
    & $\frac{187}{24}$
    & $15.202644555174946069$ \\
    $N_f C_F^2$
    & $0$
    & $0$
    & $-5.5428296865966600150$ \\
    $N_f^2 C_A$
    & $\frac{55}{18}$
    & $-\frac{577}{54}+8 \zeta_2
       -\frac{44}{9}\ln2$
    & $-4.5097441154776067583$ \\
    $N_f^2 C_F$
    & $0$
    & $\frac{257}{6}-20\zeta_2$
    & $6.1540694284057909966$ \\
    $N_f^3$
    & $\frac{20}{9}$
    & $-\frac{133}{54}+\frac{5\zeta_2}{2}
       +\frac{8}{9}\ln2$
    & $0.22772676004252931134$ \\
    \hline\hline
  \end{tabular}
  \caption{Color decomposition of the finite part of the
    four-loop hard pressure, with $T_F=1/2$,
    $16 d_F^{abc}d_F^{abc} = d_A(8C_F - 3C_A)$.
    For the  
    $N_f C_F^2$
    coefficient we obtained the candidate PSLQ fit
    $-\frac{153}{32}-\zeta_2-\frac{11}{4}\,\zeta_3+\frac{28}{3}\ln 2-2\,\zeta_2\ln 2$.
    This was found with only 5 digits to spare so
    it is not as robust as the other fits in this Letter.
    }
  \label{tab:hard-pressure}
\end{table*}

Our computational approach gives us a lot of flexibility
about what quantities we can compute: the \acp{MI} we evaluate
can be reused in any other quantity that can
be reduced to the same basis.
In this section, we give results for four such quantities:
the four-loop QCD pressure at both equal and unequal quark
chemical potentials, the phase-quenched QCD pressure, and
the QED pressure. The first two 
are new results, and the last two improve on previous numerical 
determinations at much lower precision. 
Numerical results in this work were computed to at least 26 correct digits.
Unless stated otherwise, we conservatively round them to
20 digits.

\emph{Quantum chromodynamics.} 
We first consider $SU(N_c)$ QCD with $N_f$ massless quark flavors at 
a common chemical potential $\mu$. For $N_f=3$, this corresponds to
electrically neutral quark matter in $\beta$ equilibrium.
We discuss deviations from this limit below.

The hard contribution to the \ac{NNNLO} pressure is given by
the sum of all connected four-loop vacuum Feynman diagrams
with at least one closed quark loop.  After \ac{UV}
renormalization and expansion of all prefactors in $\epsilon$,
the hard contribution takes the form~\cite{Karkkainen:2025nkz}
\begin{equation}
  p_3^h = \frac{d_A\mu^4}{16\pi^5}
  \left[
    \frac{p_{-2}^h}{(2\epsilon)^2}
    +\frac{p_{-1}^h(X)}{2\epsilon}
    +p_0^h(X)+\mathcal O(\epsilon)
  \right],
  \label{eq:hard-pressure}
\end{equation}
where $d_A=N_c^2-1$ and $X=\bar\Lambda/(2\mu)$, with
$\bar\Lambda$ the $\overline{\mathrm{MS}}$ renormalization scale.
The remaining poles are of IR origin and cancel 
against those of the soft and mixed
contributions in 
Eq.~\eqref{eq:schematics}.
Using the PSLQ algorithm~\cite{Bailey:1992TR,Bailey:1999nv},
we obtain a fully analytic form for $p^h_{-1}(X)$
\begin{align}
\frac{p^h_{-1}(X)}{N_f^2}=&\frac{11C_A+2N_f}{3}\,\ln X
+\Big(\frac{23}{6}\,\zeta_2-\frac{163}{36}\Big)C_A\nonumber\\
&+\big(11-5\,\zeta_2\big)\,C_F
+\Big(\frac{7}{24}\,\zeta_2-\frac{5}{12}\Big)N_f\,.
\label{eq:IRSinglePoles}
\end{align}
Previously, the $C_A$ coefficient was only known from
the numerical extraction in Ref.~\cite{Gorda:2023mkk}, which 
differs from our result by $2.7\sigma$.
Renormalization-group invariance fixes the scale dependence
of the finite term~\cite{Gorda:2023mkk}, which we write as
\begin{equation}
  p_0^h(X)=p_{0,2}^h\ln^2 X+p_{0,1}^h\ln X+p_{0,0}^h.
\end{equation}

Our results for the $p_{0,i}^h$ are reported in 
Table~\ref{tab:hard-pressure}. 
For $i=2$, they are simple rational numbers. 
For the $i=1$ case, previously determined numerically
in Ref.~\cite{Gorda:2023mkk}, we obtain an exact 
expression from our high-precision evaluations 
using the PSLQ algorithm.
Finally, for the $i=0$ case, obtained here for 
the first time, we present numerical 
evaluations whose uncertainty is
estimated by varying the working precision
in the solution of the \acp{DE} and 
the sampling grid in $\epsilon$. 
We conservatively quote our results to 
20 significant digits
\begin{equation}
  p_{0,0}^h=-381.97395526323423797\,,
\end{equation}
for $N_c=N_f=3$. In the 
conventions of Ref.~\cite{Gorda:2023mkk}, 
using the quantities we determined exactly, we obtain
\begin{align}c_0&=\frac{p^h_{0,0}}{9}+11\ln^2 2+\frac{67}{3}\ln 2-\frac{137}{12}\,\zeta_2\ln 2+\frac{35}{6}-\frac{175}{24}\,\zeta_2 \nonumber\\ & =-40.854329074805696718.
\end{align}

\emph{Flavor-dependent chemical potentials.} 
Given the way we set up the calculation of the four-loop 
diagrams contributing to the pressure, we can extend 
our calculation to three massless quark
flavors with different chemical potentials $\mu_u$, 
$\mu_d$, and $\mu_s$. 
While the pressure is known for arbitrary quark chemical 
potentials through \ac{NNLO}~\cite{Vuorinen:2003fs}, 
the corresponding calculation at \ac{NNNLO} would require
substantial modifications to our computational framework.
However, through cubic order, a Taylor
expansion around equal chemical potentials
is readily obtained within our framework. Indeed, coefficients of 
the expansion
contain the same class of integrals as in the equal-$\mu$ case, and so
we only need the \ac{IBP} reduction of a few additional integrals,
but no additional evaluation of \acp{MI}.

We compute the four-loop hard contribution through cubic
order in the chemical-potential differences. 
Flavor symmetry
restricts the expansion to two independent combinations,
\begin{align}
  \delta_2 &= \frac{(\mu_u-\mu)^2+(\mu_d-\mu)^2
                    +(\mu_s-\mu)^2}{\mu^2},\\
  \delta_3 &= \frac{3(\mu_u-\mu)(\mu_d-\mu)(\mu_s-\mu)}{\mu^3},
\end{align}
where $\mu=(\mu_u+\mu_d+\mu_s)/3$ is the mean quark
chemical potential.

For $N_c=N_f=3$, we obtain
\begin{align}
  \Delta p_{-2}^h &= 33\,\delta_2,\\
  \Delta p_{-1}^h &= \left[
    \frac23 p_{-1}^h(X)-\frac{93}{2}
    \right]\delta_2-13\,\delta_3,\\
  \Delta p_0^h &= \delta p_2^h(X)\,\delta_2
                 +\delta p_3^h(X)\,\delta_3,
\end{align}
where $\Delta$ denotes the difference from the corresponding
result at equal chemical potentials, keeping $\mu$ fixed.
As before, we write
\begin{equation}
  \delta p_i^h(X)=
  \delta p_{i,2}^h\ln^2 X+
  \delta p_{i,1}^h\ln X+
  \delta p_{i,0}^h.
\end{equation}
Our results for the finite coefficients are given in
Table~\ref{tab:flavor-pressure}.

\begin{table}[t]
  \centering
  \renewcommand{\arraystretch}{1.3}
  \begin{tabular}{cccc}
    \hline\hline
    $i$ & $\delta p_{i,2}^h$ & $\delta p_{i,1}^h$
        & $\delta p_{i,0}^h$ \\
    \hline
    $2$ & $-\frac{93}{2}$ & $-\frac{1285}{4}+29 \zeta_2-108\ln2$
        & $-297.27033103425456685$ \\
    $3$ & $-81$ & $-\frac{261}{2}-36\ln2$
        & $-43.890803053918240217$ \\
    \hline\hline
  \end{tabular}
  \caption{Coefficients of the quadratic ($i=2$) and cubic
    ($i=3$) corrections to the finite part of the four-loop
    hard pressure for $N_c=N_f=3$.}
  \label{tab:flavor-pressure}
\end{table}

\emph{Phase-quenched QCD.}
Our calculation also gives the difference between the 
pressures of phase-quenched and full QCD. 
At \ac{NNNLO}, this difference arises entirely from 
the two diagrams containing two quark loops connected 
by three gluon lines~\cite{Navarrete:2024zgz}, 
with quarks 
circulating either in the same or in opposite 
directions in the loops. From these diagrams, only the 
$d_F^{abc}d_F^{abc}$ color structure survives, whose coefficient
is both \ac{UV} and \ac{IR} finite. The two pressures
thus differ in a single color structure within
$p_{0,0}^h$. 
We obtain
\begin{align}
& \frac{p^{h,{\rm PQ}}_{3}-p^{h}_{3}}{p_{\rm free}/\pi^3}
= - \left( \vcenter{\hbox{\begin{tikzpicture}[scale=0.74]
\draw[quark] (0.000,1.000) -- (-0.866,-0.500);
\draw[quark] (-0.866,-0.500) -- (0.866,-0.500);
\draw[quark] (0.866,-0.500) -- (0.000,1.000);
\draw[quark] (0.000,0.500) -- (-0.433,-0.250);
\draw[quark] (-0.433,-0.250) -- (0.433,-0.250);
\draw[quark] (0.433,-0.250) -- (0.000,0.500);
\draw[gluon] (0.000,1.000) -- (0.000,0.500);
\draw[gluon] (-0.866,-0.500) -- (-0.433,-0.250);
\draw[gluon] (0.866,-0.500) -- (0.433,-0.250);
\foreach \p in {(0,1),(-0.866,-0.5),(0.866,-0.5),(0,0.5),(-0.433,-0.25),(0.433,-0.25)} \fill \p circle (1.1pt);
\end{tikzpicture}}}
+
\vcenter{\hbox{\begin{tikzpicture}[scale=0.74]
\draw[quark] (0.000,1.000) -- (-0.866,-0.500);
\draw[quark] (-0.866,-0.500) -- (0.866,-0.500);
\draw[quark] (0.866,-0.500) -- (0.000,1.000);
\draw[quark] (0.000,0.500) -- (0.433,-0.250);
\draw[quark] (0.433,-0.250) -- (-0.433,-0.250);
\draw[quark] (-0.433,-0.250) -- (0.000,0.500);
\draw[gluon] (0.000,1.000) -- (0.000,0.500);
\draw[gluon] (-0.866,-0.500) -- (-0.433,-0.250);
\draw[gluon] (0.866,-0.500) -- (0.433,-0.250);
\foreach \p in {(0,1),(-0.866,-0.5),(0.866,-0.5),(0,0.5),(-0.433,-0.25),(0.433,-0.25)} \fill \p circle (1.1pt);
\end{tikzpicture}}}
\right) \,\Bigg\vert_{d_F^{abc}d_F^{abc}}
 \nonumber \\
={} &\frac{N_f\,d_F^{abc}d_F^{abc}}{N_c}
\bigg[-1+\frac{25}{3}\zeta_2+\frac{45}{4}\zeta_3
-\frac{14}{3}\ln2 \nonumber \\
& ~~~ -\frac{44}{3}\ln^2 2
+\frac{16}{3}\ln^3 2-12\,\zeta_2\ln2\bigg],
\label{eq:phase-quenched}
\end{align}
where 
$16d_F^{abc}d_F^{abc}=d_A\,(8C_F-3C_A)$ for 
$SU(N_c)$ and $p_{\rm free}=N_cN_f\mu^4/(12\pi^2)$
is the free pressure. Our result,
fitted with PSLQ,
agrees with the numerical determination 
of Ref.~\cite{Navarrete:2024zgz}, which quotes a value 
of 3.368(7) for the same quantity at $N_c=N_f=3$.
Finding agreement with this result and identifying
a simple analytic expression is a further 
non-trivial check of our computational setup.

\emph{Quantum electrodynamics.} 
Having explored the QCD pressure in several settings, 
we now turn to QED, which requires a subset of the cut
integrals we have computed. 
Following exactly the same steps as in the QCD
calculation, we obtain
\begin{align}  \label{eq:QED}
 & p_{0,0}^{h,\text{(QED)}} ={}
  -11.085659373193320\,N_f\\
 & +30.007674451970739\,N_f^2 
  +1.8218140803402345\,N_f^3 \,, \nonumber
\end{align}
which we round to 17 digits to fit the equation.
This result can also be recovered from
Table~\ref{tab:hard-pressure} by restoring the factors of
$T_F$, taking the Abelian limit $C_A=0$, $C_F=T_F=d_A=1$,
and dividing by two the contribution of the diagrams 
in Eq.~\eqref{eq:phase-quenched}.
In particular, the coefficient of $N_f$ in Eq.~\eqref{eq:QED}
is fixed by the third row of Table~\ref{tab:hard-pressure}
and inherits the candidate PSLQ fit mentioned in the caption.
The agreement between the two approaches is a 
strong self-consistency test of our setup.
Our result improves the numerical precision of
Ref.~\cite{Karkkainen:2026yak} by several orders 
of magnitude (and the analytic expression
in Eq.~\eqref{eq:phase-quenched} implies an analytic expression for the ``Bugblatter'' diagram discussed there). The shifts in the $N_f$ and $N_f^2$ coefficients 
correspond to $2.6\sigma$ and $1.9\sigma$, respectively.

\section{Conclusion}

\begin{table}[t]
  \centering
  \renewcommand{\arraystretch}{1.2}
  \begin{tabular}{lrrr}
    \hline\hline
    Perturbative order & $P_0$ & $P_2$ & $P_3$ \\
    \hline
    $a^0$                & $1$          & $2$          & $4/3$       \\
    $a^1$                & $-2$         & $-4$         & $-8/3$      \\
    \hline
    $a^2$              & $-15.00621$  & $-17.79698$  & $-6.62617$   \\
    $a^2\ln(3a)$       & $-3$         & $-2$         & $0$         \\
    $a^2\ln X$         & $-9$         & $-18$        & $-12$       \\
    \hline
    $a^3$              & $-198.94(5)$ & $-138.92(3)$ & $-20.07690$  \\
    $a^3\ln(3a)$       & $-59.40019$  & $-33.10013$  & $-2/3$      \\
    $a^3\ln^2(3a)$     & $33/4$       & $11/2$       & $0$         \\
    $a^3\ln X$         & $-164.55590$ & $-201.17280$ & $-80.96887$  \\
    $a^3\ln^2 X$       & $-81/2$      & $-81$        & $-54$       \\
    $a^3\ln X\ln(3a)$  & $-27$        & $-18$        & $0$         \\
    \hline\hline
  \end{tabular}
  \caption{Perturbative coefficients of the full \ac{QCD}
    pressure in Eq.~\eqref{eq:full-pressure} for $N_c=N_f=3$,
    with $a=\alpha_s(\bar\Lambda)/\pi$ and
    $X=\bar\Lambda/(2\mu)$. The uncertainties in parentheses
    originate from the finite part of the soft
    contribution~\cite{Gorda:2021kme} and are fully correlated.}
  \label{tab:full-pressure}
\end{table}

In this Letter, we have computed the four-loop hard contribution
to the pressure of cold QCD, completing its determination through
\ac{NNNLO} nearly half a century after the corresponding
\ac{NNLO} calculation.

Our calculation brings techniques developed over the last several decades in collider physics
to the study of cold and dense matter.
By \textit{simultaneously} reducing both loop and phase-space
integrals to  a manageable set of
\acp{MI}, we obtain a fully automated, semi-analytic
framework with systematically improvable numerical precision.
For the four-loop quantities we consider, we obtain,
at a very modest computational cost,
a conservatively estimated precision of 20 
significant digits. This is well beyond
the precision obtained previously for this type of 
calculations, and does not yet test the limits of our approach.

Organizing the calculation in terms of \acp{MI} has the
additional advantage that these can be reused in subsequent
calculations. We have demonstrated this by extending our results
to unequal quark chemical potentials without having to evaluate
any additional \acp{MI}. The same framework provides
a systematic approach to higher perturbative orders and to
other observables at finite density.

The perturbative pressure of cold QCD is an important
constraint on the equation of state at densities realized
in neutron-star cores~\cite{Komoltsev:2021jzg,Gorda:2022jvk}.
Together with astrophysical observations, these constraints
have played an important role in the discussion of the possible
existence of deconfined quark matter in neutron-star
cores~\cite{Annala:2019puf,Annala:2023cwx}.

With these applications in mind, we collect here the full
\ac{NNNLO} pressure of cold quark matter, combining our
results for the hard contribution with the soft and mixed
contributions~\cite{Gorda:2021kme,Gorda:2023mkk}, 
which we have generalized to unequal chemical potentials~\cite{newapp}.
For three massless quark flavors, through cubic order in
the chemical-potential differences, we obtain
\begin{equation}
  p = \frac{3\mu^4}{4\pi^2}
  \left[P_0+\delta_2 P_2+\delta_3 P_3\right],
  \label{eq:full-pressure}
\end{equation}
where the perturbative expansions of $P_0$, $P_2$, and
$P_3$ are given in Table~\ref{tab:full-pressure}.
In particular, $P_0$ gives the pressure of electrically
neutral quark matter in $\beta$ equilibrium, normalized
to that of a free quark gas.

The \ac{NNNLO} pressure obtained here will provide a key
input to future inference studies aimed at determining
whether neutron stars contain cores of deconfined quark
matter.

\section{Acknowledgments}

The work of S.A.~is supported by the Ram\'on y Cajal program under grant RYC2024-048348-I. The work of M.D.~was funded by the European Union (ERC, grant agreement No.~101044599). Views and opinions expressed are, however, those of the authors only and do not necessarily reflect those of the European Union or the European Research Council Executive Agency. Neither the European Union nor the granting authority can be held responsible for them.  A.K. was supported by the Research Council of Norway through
the FRIPRO programme (CoreQCD, project number
361873). We note that the publication of this manuscript is coordinated
with that of an independent determination of $c_0$ using
\ac{TLTD}~\cite{toappear-4L-QCD}. The results of
the two calculations are in agreement.

\bibliography{biblio}

\end{document}